\documentclass[reprint, aps, superscriptaddress, prb]{revtex4-2}
\usepackage{graphicx}
\usepackage{float}
\usepackage{amsmath}
\usepackage{amsfonts}
\usepackage{svg}
\usepackage{physics}
\usepackage{commath}
\usepackage{multirow}
\usepackage[utf8]{inputenc}
\usepackage[margin=1in]{geometry}
\usepackage{comment}
\usepackage{dcolumn}
\usepackage{bm}
\usepackage{textgreek}
\usepackage{xr-hyper}
\usepackage{hyperref}
\usepackage[capitalize]{cleveref}
\usepackage{placeins}
\usepackage{verbatim}
\usepackage{amssymb}
\usepackage{braket}

\begin{document}

\preprint{APS/123-QED}

\title{Optical coherent population trapping in a silicon colour centre}

\author{Nicholas Brunelle}
\affiliation{Department of Physics, Simon Fraser University, Burnaby, British Columbia, Canada}
\affiliation{Photonic Inc., Coquitlam, British Columbia, Canada}
\author{Simon A. Meynell}
\affiliation{Department of Physics, Simon Fraser University, Burnaby, British Columbia, Canada}
\affiliation{Photonic Inc., Coquitlam, British Columbia, Canada}
\author{Camille Bowness}
\affiliation{Department of Physics, Simon Fraser University, Burnaby, British Columbia, Canada}
\affiliation{Photonic Inc., Coquitlam, British Columbia, Canada}
\author{Oney Soykal}
\affiliation{Photonic Inc., Coquitlam, British Columbia, Canada}
\author{Melanie Gascoine}
\affiliation{Department of Physics, Simon Fraser University, Burnaby, British Columbia, Canada}
\affiliation{Photonic Inc., Coquitlam, British Columbia, Canada}
\author{Michael Thewalt}
\affiliation{Department of Physics, Simon Fraser University, Burnaby, British Columbia, Canada}
\affiliation{Photonic Inc., Coquitlam, British Columbia, Canada}
\author{Stephanie Simmons}
\affiliation{Department of Physics, Simon Fraser University, Burnaby, British Columbia, Canada}
\affiliation{Photonic Inc., Coquitlam, British Columbia, Canada}
\author{Daniel Higginbottom}
\email{Contact author: dhigginb@sfu.ca}
\affiliation{Department of Physics, Simon Fraser University, Burnaby, British Columbia, Canada}
\affiliation{Photonic Inc., Coquitlam, British Columbia, Canada}

\date{\today}

\begin{abstract} 

Silicon colour centres have emerged as promising spin-photon interfaces (SPIs) to provide a platform for distributed quantum computing and long-distance quantum communications. The T centre is at the forefront of silicon colour centre SPIs, featuring spin-dependent optical emission in the telecommunications O-band. T centre devices for quantum computing and communications will require precise control of both the optical and spin degrees of freedom. Here we report the first coherent optical preparation of silicon colour centre spins. We demonstrate coherent population trapping (CPT) of electron spins in cavity-integrated T centre devices and perform the highest resolution optical spectroscopy of the T centre to date, made possible by the narrow two-photon CPT resonance. We demonstrate that the T centre's optical transitions can preserve ground state coherence and manipulate the electron spin through quantum interference. Furthermore, we demonstrate optical Rabi oscillations and achieve a significant improvement in optical coherence with a resonance checking scheme. These results are the first steps towards optically driven spin control of silicon colour centres.

\end{abstract}

\maketitle

\section{Introduction}

Solid state colour centres have been studied for use as qubits in quantum computing and quantum networking architectures \cite{Weber2010, Awschalom2018, Childress2013DiamondNetworks}. These colour centres operate as spin-photon interfaces (SPIs) \cite{Aharonovich2016, Bernien2012, Morioka2020spincontrolled, Economou2016Spin-photonCenters, Sandholzer2026apr}, which store quantum memory in spin qubits with long coherence times, and connect these spin qubits through photon emission. Spin-dependent single-photon emission enables remote entanglement \cite{Cabrillo1999, Barrett2005}, a necessity for distributed quantum computing \cite{Simmons2024, Wei2025UniversalDistributed, Gliniasty2024SpinOptical} and quantum networks \cite{Pompili2021, Stas2022robust, Knaut2024EntanglementNetwork}.

In addition to standard magnetic field spin control, SPIs permit two-photon quantum interference schemes in which two coherent fields addressing the same excited state provide a coherent optical interface to the spin qubits. Coherent population trapping (CPT) is a two-photon resonance effect in which the optical transitions prepare a ground state spin superposition `dark state' 
\begin{equation}
    \ket{D}=a\ket{\downarrow}+(1-a)e^{i\phi}\ket{\uparrow} \,,
\end{equation}
with no emission out of the excited state. Here $a$ and $\phi$ are set by the relative amplitude and phase of the optical fields. CPT can be used for spin state initialization and readout \cite{Gray1978, Yale2013, Pingault2014All-opticalDiamond, Rogers2014, Xia2015} and demonstrates the coherence required for optical spin control \cite{Yale2013, Koong2026CoherentTransitions, Adambukulam2025CoherentDiamond}. It has been demonstrated with single emitters in diamond \cite{Yale2013, Pingault2014All-opticalDiamond, Rogers2014, Adambukulam2025CoherentDiamond} and rare earth ion crystals \cite{Xia2015, Ulanowski2026Cavity-enhancedQubits}. 

The silicon T centre is a solid state SPI that has garnered attention due to its native integration in silicon and spin-dependent emission in the telecommunications O-band. Spin control of the T centre using microwave (MW) or radio frequency (RF) magnetic fields has demonstrated excellent spin coherence in the bulk ($T_{2,\text{H}}>1$~s, $T_{2,\text{e}}>2$~ms) \cite{Bergeron:2020_PRX} and in devices ($T_{2,\text{H}}>200$~ms, $T_{2,\text{e}}>200~\mu$s) \cite{Photonic2024} including long-lived entangled states \cite{Song2026Entanglement}. CPT has been observed between microwave transitions in the T centre ground state \cite{Higginbottom2023memory}. However, the T centre's optical transition is relatively noisy. It is susceptible to electric field noise that causes spectral diffusion (SD) and optical dephasing, and reduces photon indistinuishability to a narrow range of short-time correlations \cite{Photonic2024}. This presents a challenge for coherent optical operations. There has been great progress increasing the coherence of silicon colour centre emission, including the T centre's, through Purcell enhancement in 1D photonic crystal nanocavities \cite{Johnston_2024_CavityCoupledTcentre, Islam_2024_SingleTcentre}, 2D photonic crystal cavities \cite{Redjem2023DefectAcceleration, Saggio2024CavityEnhanced}, and bullseye gratings \cite{Lefaucher2024BrightSingle}.

In this work we explore coherent optical properties of the cavity-coupled T centre: we demonstrate optical Rabi oscillations with visibility enhanced by a resonance check scheme, measure the dynamic optical linewidth by pump-probe spectroscopy, and demonstrate coherent population trapping in the T centre's electron spin qubit. Two-photon interference allows us to perform high-resolution spectroscopy of the electron and nuclear spins without MW control. 

\section{Nanobeam Cavity-Integrated T Centres}

The silicon T centre has zero-phonon emission at 1326~nm (226.1~THz) due to recombination of its lowest-energy bound exciton excited state, TX$_0$ \cite{Bergeron:2020_PRX}. For the most common isotopic variant, the T centre ground state, T$_0$, has an electron spin ($S=1/2$) and a hydrogen nuclear spin ($I=1/2$), which are coupled through an anisotropic hyperfine interaction \cite{Brunelle2026SiliconT}. Prior to this work, the linewidth of this transition prohibited optically resolving the hyperfine coupling to the nuclear spin \cite{Brunelle2026SiliconT, Bowness2025}.

\begin{figure}
    \centering
    \includegraphics[]{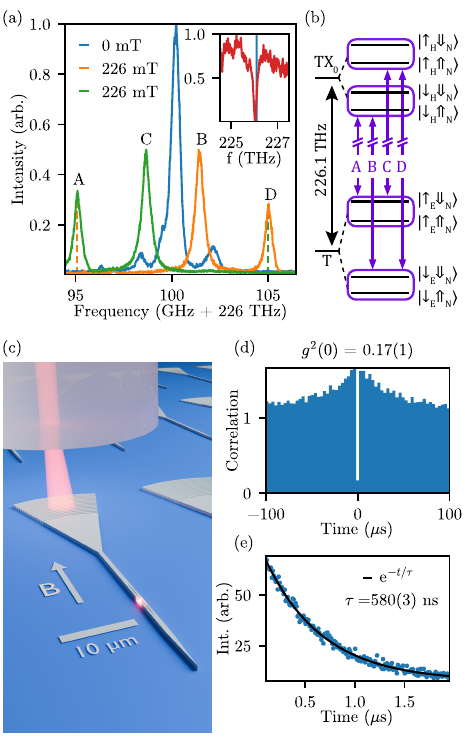}
    \caption{(a) Photoluminescence excitation (PLE) spectra of a cavity-coupled T centre at 0 and 226~mT. Pump laser for 226~mT spectra located at vertical dashed line of the corresponding color. (inset) T centre PLE spectrum relative to cavity reflection spectrum. (b) T centre energy level diagram. (c) Rendering of resonant excitation of a T centre coupled to the nanobeam photonic cavity device. (d) Raw g$^{2}(\text{t})$ correlation measurement on the resonantly excited T centre. (e) Histogram of T centre emission in the detection window.}
    \label{fig:T centre}
\end{figure}

In this work we isolate a single T centre in a 1D photonic crystal (PhC) nanobeam cavity with $Q=1300(200)$ fabricated from the $200$~nm device layer of an isotopically purified $^{28}$Si SOI wafer. The T centre is 62~GHz off-resonance from the centre of the cavity, as shown in \cref{fig:T centre}(a), with excited state lifetime of 580(3)~ns, see \cref{fig:T centre}(e). We estimate a Purcell factor of 12.5 from the 885~ns bulk lifetime \cite{Kazemi2026GiantIsotope} assuming a DWF of 0.23 \cite{Bergeron:2020_PRX} and quantum efficiency of 0.183 \cite{Kazemi2026GiantIsotope}. The PhC cavity is waveguide-coupled, with coupling to an optical fibre by a tapered grating coupler with 55\% coupling efficiency. A schematic of the experiment is shown in \cref{fig:T centre}(c).

\begin{figure}
    \centering
    \includegraphics[]{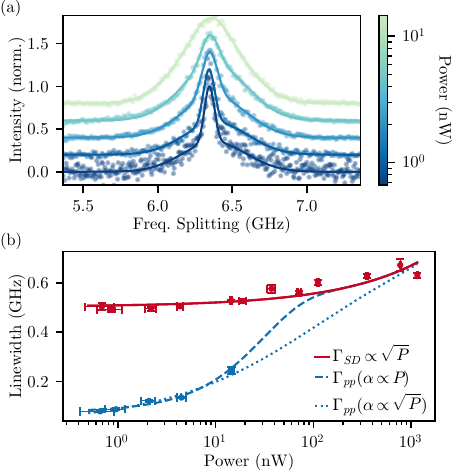}
    \caption{Pump-probe PLE at 226~mT. (a) Power sweep of PLE spectra for the A-B $\Lambda$-system demonstrating narrowing of the pump-probe antihole linewidth below the spectral diffusion linewidth (staggered). The power ratio between the laser addressing transition A to the laser addressing transition B is fixed at 3:1. Solid lines are the sum of a fitted Voigt peak and a Gaussian fixed to the inhomogeneous linewidth. (b) Power dependence of the pump-probe PLE linewidth (blue), with both linear (dashed) and square root (dotted) power dependence fit, and the full inhomogeneous spectral diffusion linewidth from sweeping both laser frequencies in tandem  (red, see SM), with square root power dependence fit.}
    \label{fig:PLE}
\end{figure}

We apply an external magnetic field $B=226$~mT approximately along the $<$110$>$ crystal axis (parallel to the direction of the nanobeam cavity waveguide) which lifts the spin state degeneracy and splits the transition between T$_0$ and TX$_0$ into four optically-resolvable transitions (see \cref{fig:T centre}(a)) according to the atomic Hamiltonian
\begin{equation}\label{eq:Ha} 
H_\mathrm{a} = \mu_\text{B}B\left( \frac{g_\text{e}}{2} \left( \ketbra{1}{1}-\ketbra{0}{0}\right) + \frac{g_\text{h}}{2} \left( \ketbra{3}{3} -\ketbra{2}{2} \right) \right) 
\end{equation}
with ground states $\ket{0}=\ket{\downarrow_\text{e}}$ and $\ket{1}=\ket{\uparrow_\text{e}}$, and excited states $\ket{2}=\ket{\downarrow_\text{h}}$ and $\ket{3}=\ket{\uparrow_\text{h}}$.
We measure a hole spin g-factor of $g_\text{h}=1.1$, consistent with the z0 or z2 orientations with a 8.4(2)$^\circ$ azimuthal field misalignment from $<$110$>$  \cite{Clear2024optical}.

We perform two-colour photoluminescence excitation (PLE) spectroscopy by two methods. In the first, we sweep two lasers in tandem with a fixed detuning equal to the ground state splitting $\omega_1 - \omega_2 = \Delta_e = \mu_B B$, which yields the inhomogeneous, or long-time, SD linewidth $\Gamma_\mathrm{SD} = 503(2)$~MHz. This is consistent with the 528(1)~MHz zero-field SD linewidth measured by single laser PLE at $P=14$~nW. Recently, diode-integrated centres with white-light photo-neutralization have reported linewidths as low as $120$~MHz \cite{Zhang2026ResolvingWaveguides}, but no published cavity-coupled T centre reports a narrower passive SD linewidth (no resonance checking, no photoneutralization).

In the second PLE method, we fix $\omega_1 = \omega_A$ and sweep $\omega_2$. This ``pump-probe'' PLE produces narrower lines at low power, with a minimum linewidth of $78(4)$~MHz, shown in \cref{fig:PLE}(a). The narrow peak sits on a broader base with width $\sim \Gamma_\mathrm{SD}$. This effect can be understood as a PLE `anti-hole' \cite{Deabreu2023waveguide}, or an effective resonance check on the probe PLE due to the pump laser. The pump-probe linewidth is determined by the SD time dynamics and power dependence.

We fit the pump-probe linewidth $\Gamma_\mathrm{pp}$ to an Ornstein-Uhlenbeck SD process \cite{Uhlenbeck1930OnMotion} with power-dependent diffusion rate, $\alpha$,
\begin{equation}
\Gamma_\mathrm{pp} = \Gamma_\text{SD} \left( 1-\exp{\frac{-1}{\alpha(P) t_\mathrm{dif}}} \right)
\end{equation}
The diffusion time $t_\mathrm{dif}$ is set to the characteristic ground state spin pumping time. We determine $t_\mathrm{dif}$ using a master-equation model of the reduced three-level Hamiltonian with one excited state. For the pump A, probe B $\Lambda$-system corresponding to the data in \cref{fig:PLE}(b), $\ket{2} =\ket{\downarrow_\text{h}}$ and the initial state of the system is $\ket{0}$. We set $t_\mathrm{dif}$ to the time when $\expval{1} = 1/e$ when only pumping A: $\ket{1} \leftrightarrow \ket{2}$. The Jaynes-Cummings interaction Hamiltonian for excitation on A and B is
\begin{equation}
\label{eqn:int_ham}
\begin{split}
    H_I(t)=&\frac{1}{2}[\Omega_{02}(t)e^{-i\Delta_{02} t}\ketbra{0}{2}+\\
    &\Omega_{12}(t)e^{-i\Delta_{12} t}\ketbra{1}{2}]+ \mathrm{H.C.} \,,
\end{split}
\end{equation}
where $\Omega_{ij}$ and $\Delta_{ij}$ are the Rabi frequency and detuning of the optical field addressing the transition $\ket{i}\leftrightarrow\ket{j}$, $\Gamma=1/\tau$ is the excited state decay rate, $\gamma$ is the excited state dephasing, and $\gamma_\text{e}$ is the electron spin dephasing. The Lindbladian collapse operators are
\begin{eqnarray}
    C_\Gamma=&\sqrt{\Gamma/2}\ketbra{0}{2}+\sqrt{\Gamma/2}\ketbra{1}{2}\,,\\
    C_\gamma=&\sqrt{\gamma}\ketbra{2}{2}\,,\\
    C_{\gamma_\text{e}}=&\sqrt{\gamma_\text{e}}\ketbra{1}{1}\;.
\end{eqnarray}
As the combined optical power, $P$, is swept, we find good agreement to the pump-probe linewidth for both square root and linear dependence of $\alpha$ on $P$ over the measured range as shown in \cref{fig:PLE}(b).

\section{Optical Coherent Population Trapping}

\begin{figure}
    \centering
    \includegraphics[]{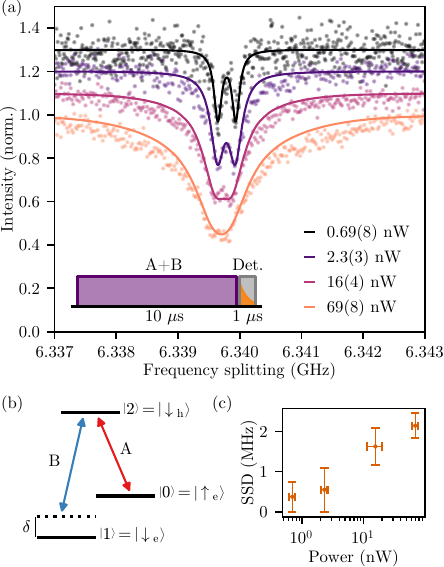}
    \caption{(a) Two-photon PLE measurement of the A-B CPT resonance at different powers (staggered). The power ratio between the two lasers is fixed the same as in \cref{fig:PLE}. 
    (b) CPT energy level diagram.
    (c) Magnitude of spin SD determined from the fits of the CPT resonance line shapes as a function of power.}
    \label{fig:CPT}
\end{figure}

The same $\Lambda$ scheme used in the pump-probe PLE measurements permits optical CPT. Using a two-tone optical pulse derived from a cavity-locked laser ($\delta \omega < 2$~kHz/day), we sweep $\omega_2$ about $\Delta_e$ and observe the two-photon CPT resonance as a narrow dip in the luminescence at $\omega_1 = \omega_2$, as shown in \cref{fig:CPT}. Pulsed excitation is necessary to separate the luminescence from the excitation lasers. In order to approximate steady-state conditions, the optical pulse length is set to 10~$\mu\text{s} \gg 1/\Gamma$. At shorter timescales, the two-photon resonance is Fourier limited (see SM).

At low optical powers, we resolve two CPT resonances with a splitting of 290(13)~kHz, corresponding to the effective hyperfine (A$_\text{eff}$) for the z0 or z2 orientation and a 8.5(5)$^\circ$ azimuthal and 0.0(1)$^\circ$ zenith angle from $<$110$>$ \cite{Brunelle2026SiliconT}. To model the observed CPT behavior, we treat the nuclear spin as a quasi-static perturbation to \cref{eq:Ha}
\begin{equation}
H_{\downarrow_\text{n}, \uparrow_\text{n}} = H_\mathrm{a} \pm \frac{A_\text{eff}}{2}\left( \ketbra{0}{0} - \ketbra{1}{1} \right) \,,
\end{equation}
and simulate two independent steady state solutions, which we average together. Our nuclear-spin average model captures the two dips with $\sim50\%$ contrast. We extract a true CPT contrast of 55\% (33\%) in the high (low) power dataset. Our model fits $\gamma_\text{e}=48(31)$~kHz from our lowest power linewidth, 175(2)~kHz, which approaches the Fourier limit of our pulse bandwidth, 100~kHz. From this $\gamma_\text{e}$, we can bound the electron spin T$_{2,\text{e}}^* \geq 7(4)~\mu\text{s}$, which lies between the T$_{2,\text{e}}^*=2.7(1)~\mu$s measured by Song, et al. in natural silicon devices \cite{Song2026Entanglement} and the T$_{2,\text{e}}^*=22.8(2)~\mu$s measured by Afzal, et al. in isotopically purified $^{28}$Si devices \cite{Photonic2024}.

\begin{figure*}[t!]
    \centering
    \includegraphics[]{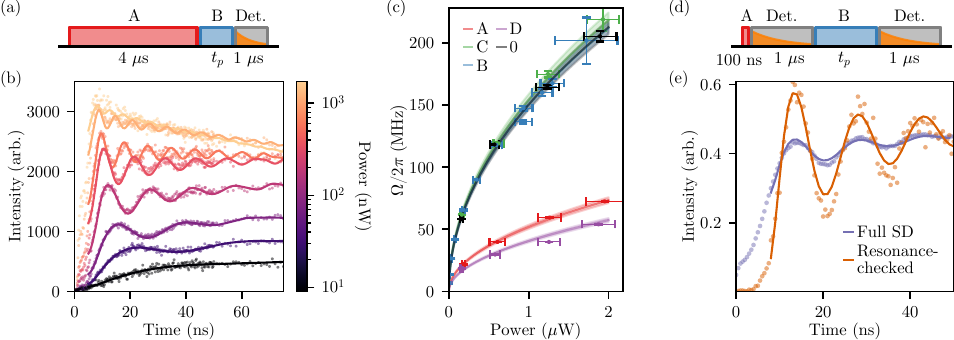}
    \caption{(a) Pulse sequence for B transition optical Rabi oscillations. (b) B transition optical Rabi oscillation data (scattered) and model fits (solid) as a function of laser power. (c) Measured Rabi frequencies as a function of power of the four spin-dependent transitions at 226~mT, and the degenerate ZPL transition at 0~mT. The measured conversion factors between optical power and Rabi frequency are [A, B, C, D, 0]=[1.64(5), 4.74(9), 4.88(14), 1.28(4), 4.76(13)]~$\text{MHz}/\sqrt{\text{nW}}$. (d) Pulse sequence for B transition optical Rabi oscillation measurement following a resonance check. (e) Optical Rabi oscillations of the B transition with and without post-selection on a successful resonance check. Solid lines correspond to the fit of our model to the data.}
    \label{fig:Rabi}
\end{figure*}

The increase in linewidth of the CPT resonance is not fully accounted for by the power broadening as determined from the optical Rabi frequency scaling with power in \cref{sec:Rabis}. We include an additional quasi-static spin SD (SSD) term that accounts for slow variations in the electron Zeeman splitting, incorporated through a change in the magnetic field, $\delta B$. The excited state population is the ensemble average $\expval{e}_\mathrm{SSD} = \int_{\delta B} \expval{e} \exp{{\frac{-\delta B^2}{2\sigma_\text{B}^2}}}$ for a SSD linewidth $\sigma_\text{SSD}=g_\text{e}\mu_\text{B}\sigma_\text{B}$. We find that this term grows with increased laser power, \cref{fig:CPT}(c), suggesting that the laser may be driving the spin bath of the local environment.

These results demonstrate the ability to coherently address the T centre electron spin through its optical transitions and resolve the hydrogen nuclear spin hyperfine coupling, which is two orders of magnitude smaller than optical linewidth $\Gamma_{\rm pp}$ and three orders of magnitude smaller than the SD linewidth $\Gamma_{\rm SD}$. 

\section{Optical Transition Rabi Oscillations}\label{sec:Rabis} 

We measure optical Rabi oscillations on all four transitions A--D. We initialize the system by optical pumping with a 4~$\mu$s pulse addressing the opposite ground state, excite for time $t_p$ on the desired optical transition, and then measure the excited state population from the photon count rate in a fixed detection window. The pulse sequence and exemplary data for transition B are shown in \cref{fig:Rabi}(a) and (b). We measure a maximum Rabi frequency $\Omega_\mathrm{B}$ of $2\pi\times202(9)$~MHz. We observe low oscillation visibility ($<20\%$) with oscillations vanishing at both low and high power. At low excitation power, the oscillation is damped by the pure optical dephasing $\gamma$ and relaxation $\Gamma = 1/580$~ns fixed by the excited state lifetime. Our model fits values of $\gamma$ between 5--30~MHz, consistent with $\Gamma_\text{pp}\geq2\gamma$ for the measured values of $\Gamma_\text{pp}$ in \cref{fig:PLE} and similar to the 17~MHz upper bound on the homogeneous linewidth of a T centre reported by Zhang et al. \cite{Zhang2026ResolvingWaveguides}.

We observe that the loss in visibility at high power coincides with a decay in signal faster than $\Gamma$. That is, at high powers the laser is increasing the excited state decay rate. One possible explanation is laser-induced ionization of the T centre to the dark T$^-$ charge state, similar to the recently observed E-field-dependent charge-state dynamics \cite{Dobinson2026Stark}. We amend the model from \cref{eqn:int_ham} by adding a dark state $\ket{d}$ with lifetime $\tau_\mathrm{d}$, and power-dependent relaxation from $\ket{e} = \ket{2}$ to $\ket{d}=\ket{4}$, 
\begin{equation}
    C_d=\sqrt{\Gamma_{42}}\ket{4}\bra{2}\;.
\end{equation}
We find $\Gamma_{42}$ increases monotonically from $2\pi\times220(70)$~kHz to $2\pi\times10.01(6)$~MHz, and is consistent across all four optical transitions A--D (see SM). We observe the same apparent dark-state decay pathway in the zero-field Rabi measurements, with a higher rate.

SD dampens the observed Rabi oscillations at all powers. SD is modeled as a quasi-static excited state detuning $\Delta$, and the excited state population is the ensemble average $\expval{e}_\mathrm{SD} = \int_\Delta \expval{e} \exp{{\frac{-\Delta^2}{2\sigma_\text{SD}^2}}}$ for a SD linewidth $\sigma_\text{SD}$.

We extract the fitted Rabi frequency, $\Omega$ for all four transitions as a function of power, shown in \cref{fig:Rabi}(b). We find the transitions B and C have higher frequency (and therefore dipole strength) than A and D by a ratio of about 3.3:1, seen by the Rabi frequency dependence on power. Additionally, comparing transition B to C, we observe a Rabi asymmetry accounted for by increased coupling strength closer to the cavity resonance. A larger asymmetry between transitions A and D ($1.28(6):1$) is only partially accounted by the cavity detuning difference; see Supplemental Material for further discussion.

Finally, we implement a resonance-check scheme \cite{Bowness2025, Zhang2026ResolvingWaveguides} and observe not only a reduced 145~MHz checked-PLE linewidth, but also an improvement in the Rabi fringe visibility. The RC-Rabi pulse sequence is shown in \cref{fig:Rabi}(d). A short (100~ns), low-intensity initialization pulse on the A transition also serves as the check pulse. It is  followed by a measurement window for the check photons, and then the optical pulse on the B transition for Rabi measurement. Post-selecting on check photons produces a significant increase in the fringe visibility of the observed Rabi oscillations from 7.5(2)\% to 42(1)\%. This shows that the optical pi pulse fidelity can be improved by resonance checking. The RC-Rabi visibility could be further improved by spectrally filtering the check photon on transition B to confirm initialization to $\ket{0}$.

\section{Conclusion}

We have demonstrated coherent resonant optical addressing of the optical transitions and electron spin qubit of a cavity-integrated T centre. Our measurements of optical Rabi oscillations explore how SD limits on-demand photon generation, and how this can be improved by a resonance-check scheme. Through optical CPT, we prepare a spin superposition state with coherence sufficient to optically resolve the sub-MHz hyperfine coupling between the electron and nuclear spin; a first for any silicon colour-centre. We fit a single, consistent model that describes the power-dependent excited state spectral diffusion, charge state dynamics, ground state hyperfine, power-dependent spin spectral diffusion, and optical dephasing. In total, this provides a comprehensive picture of the T centre's coherent spin-optical interface and establishes several capabilities towards all-optical spin control. 
\newline
\newline

See Supplemental Material for supporting content.

\begin{acknowledgments}

This work was supported by the Natural Sciences and Engineering Research Council of Canada (NSERC) through Discovery grants to DBH; SS; and MT; and the Quantum Alliance Consortium ARAQNE, the New Frontiers in Research Fund (NFRF), the Canada Research Chairs program (CRC), the Canada Foundation for Innovation (CFI), the B.C. Knowledge Development Fund (BCKDF), and the Canadian Institute for Advanced Research (CIFAR) Quantum Information Science program.

\end{acknowledgments}

%

\clearpage
\onecolumngrid
\setcounter{figure}{0}
\renewcommand{\thefigure}{S\arabic{figure}}
\setcounter{table}{0}
\renewcommand{\thetable}{S\arabic{table}}
\setcounter{equation}{0}
\renewcommand{\theequation}{S\arabic{equation}}
\setcounter{section}{0}
\renewcommand{\thesection}{S\arabic{section}}
\newgeometry{
    left=0.75in,
    right=0.75in,
    top=0.75in,
    bottom=0.75in
}

\begin{center}
    {\large\bfseries Supplemental Material: Optical coherent population trapping in a silicon colour centre}\\[1em]
    {\normalsize Nicholas Brunelle,$^{1,2}$ Simon A. Meynell,$^{1,2}$ Camille Bowness,$^{1,2}$ Oney Soykal,$^{2}$ Melanie Gascoine,$^{1,2}$ Michael Thewalt,$^{1,2}$ Stephanie Simmons,$^{1,2}$ Daniel Higginbottom$^{1,2}$}\\
    {\small\it $^{1}$Department of Physics, Simon Fraser University, Burnaby, British Columbia, Canada}\\
    {\small\it $^{2}$Photonic Inc., Coquitlam, British Columbia, Canada}
\end{center}

\vspace{1em}

\section{Excitation setup}

In order to coherently probe narrow spectral phenomenon such as coherent population trapping (CPT), we require laser stability/linewidth $\sim 10$~kHz. We lock our seed laser, a Toptica DL100 pro, to a resonance of a custom Fabry-Perot reference cavity from Stable Laser Systems using a Pound-Drever-Hall lock \cite{Drever1983, Black2001}. The specified drift of the cavity resonance is $<1$~kHz per day, and through a self-homodyne measurement, we find that the laser linewidth was measurement bandwidth limited for the 25~km delay to $<2$~kHz. This linewidth is sufficient to properly resolve all spectral features measured in this work.

We tune the stabilized laser frequency by electro-optic modulation with the MXIQER-LN IQ phase modulators from Exail. The laser is divided into two paths, allowing for two mutually coherent fields with independent frequencies. These modulators produce a single tunable sideband with $\gtrsim20$~dB suppression of the carrier and opposite sign sideband, and provide tunability up to 15~GHz. The frequency sources for the modulation are a Keysight E8257 on one channel and a Stanford Research Systems SG386 on the other channel.

\section{Sample}

All measurements in this work are performed on the same $20\times20$~mm silicon-on-insulator (SOI) chip, diced from wafers procured from Lawrence Semiconductor. The 200~nm SOI device layer is isotopically purified $^{28}$Si. Devices are defined by positive-tone e-beam lithography performed with a JEOL JBX-8100FS at the UBC Quantum Matter Institute, and etched at SFU's 4D Labs. T centres are generated using the two-stage implant and anneal process published in Ref.~\cite{MacQuarrie_2021_GeneratingT} 

\section{PLE dynamics} \label{sec:ple analysis}

\begin{figure*}
    \centering
    \includegraphics[]{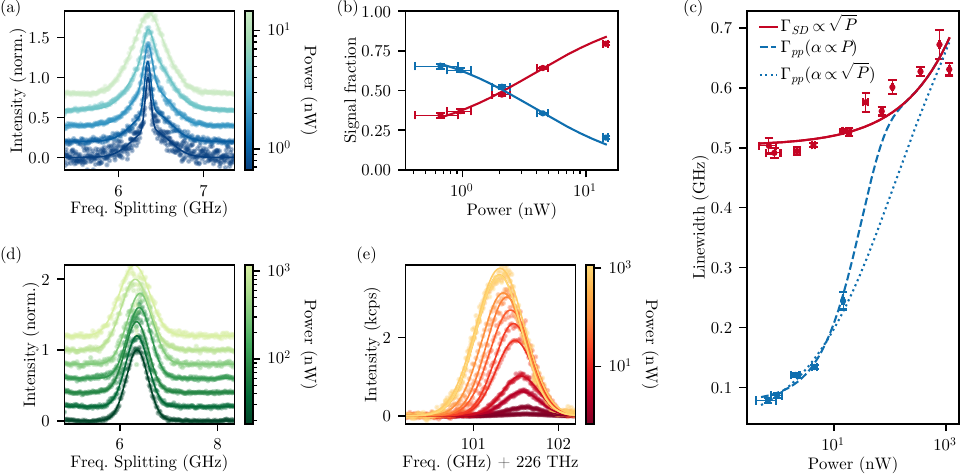}
    \caption{(a) Low power pump-probe spectra demonstrating linewidth narrowing from the effective resonance checking of the excitation method. (b) Fraction of the signal corresponding to the narrowed anti-hole line (blue) and the full SD line (red). (c) Measured linewidths of the low power pump-probe resonance-checked component (blue), and the two-laser spectra (red) with corresponding fit lines showing convergence at higher powers ($>1~\mu$W). (d) Higher power pump-probe spectra, where the linewidth matches the observed SD linewidth. (e) Two-laser spectra demonstrating the full SD linewidth at different powers. At higher powers, the frequency splitting is adjusted due to the broadening of the CPT resonance.}
    \label{fig:PLE sm}
\end{figure*}

Under an applied magnetic field, at least two optical fields are needed to relieve hyperpolarization into a single ground state and measure photoluminescence. We use two methods of two color PLE to measure the spectral position and width of the T centre's transitions: pump-probe (PP) and two-laser sweep (TL) measurements. In a PP measurement, the pump laser frequency is fixed on one transition, while the probe laser frequency is swept in the frequency range of another transition. In a TL measurement, both lasers act as probe lasers as both frequencies are swept in tandem with a fixed frequency separation set approximately to the electron spin splitting. The PP and TL data for excitation laser powers between 0.6~nW and $1.2~\mu$W is shown in \cref{fig:PLE sm}.

At higher laser powers the Gaussian linewidths measured by PP and TL measurements agree, but we find that the lineshape begins to deviate below a combined laser power of $\approx15$~nW. While the TL linewidth bottoms out at 503(2)~MHz, the PP linewidth continues to narrow. Similar to PLE utilizing a resonance check to mitigate the effects of spectral diffusion (SD) \cite{Bowness2025}, this narrowed peak appears on top of a wider background feature. We believe that the SD in this sample has a characteristic timescale longer than previously measured samples, allowing for an effective resonance check to occur due to the difference in emission and diffusion timescales.

In the PP measurement, the pump laser sets the resonance location. We pump on the A transition, initializing into the $\ket{\uparrow_\text{e}}$ state. When we then probe over the B transition, excitation, at a rate faster than the diffusion rate, will occur for a narrowed range about the spectral location. For a TL measurement, however, this additional narrowing is not observed because the the frequency separation is fixed.

For our analysis of this phenomenon, we assume that the TL linewidth represents the full SD linewidth. We begin by fitting the TL Gaussian linewidths as a function of power, with $\Gamma_\text{SD}=\Gamma_\text{SD,0}+a\sqrt{P}$, finding a low power SD linewidth of $\Gamma_\text{SD,0}=503(2)$~MHz and scaling factor of $a=5.3(3)~\text{MHz}/\text{nW}^2$. We use this $\Gamma_\text{SD}$ power dependence to fix the SD magnitude in our fits of Rabi oscillations and CPT.

To fit the PP linewidth, we assume that the total SD for a given power remains the same as measured in the TL measurement. We then consider the behavior at two different time scales; the correlated short-term and uncorrelated long-term scales. Under an Ornstein-Uhlenbeck (OU) process, the linewidth after time $t$ with a diffusion rate $\alpha$ will be
\begin{equation}\label{eq:gamma(t)}
    \Gamma_\mathrm{pp}=(1-e^{-2\alpha t})\Gamma_\text{SD}\, ,
\end{equation} 
which approaches $\Gamma_\text{SD}$ in the long time limit.

For a short time ($t\lesssim 1/\alpha$) after the pump has initialized the system, photon emission will depend on the probe laser's spectral position relative to the Gaussian distribution with linewidth $\Gamma_\mathrm{pp}$. For longer times, the spectral position of the transition will have diffused about the full SD distribution. Photon emission will then depend on the transition diffusing to the position of the laser, which follows the Gaussian distribution with linewidth $\Gamma_\text{SD}$. As the excitation power is changed, it is possible that both $t$ and $\alpha$ change.

In our fits of the PP dataset, we track $\Gamma_\mathrm{pp}$ as a function of power from the narrowed linewidths in \cref{fig:PLE sm}(a). We use a double Voigt function fit, where the Lorentzian component linewidth is fixed to the lifetime-limited linewidth and the gaussian component linewidth for the broad background feature is fixed to that found in the TL fit. The values for $\Gamma_\mathrm{pp}$, are found in \cref{fig:PLE sm}(c). We also track the peak amplitude fractions of these two components in \cref{fig:PLE sm}(b). We fit the short time scale fraction (blue) to the sigmoid function
\begin{equation}
    f(P)=f_0*(1-P/(P_0 + P))\; .
\end{equation}
Our fit gives values $P_0=3.8(2)$~nW and $f_0=0.21(2)$.

\begin{figure*}
    \centering
    \includegraphics[]{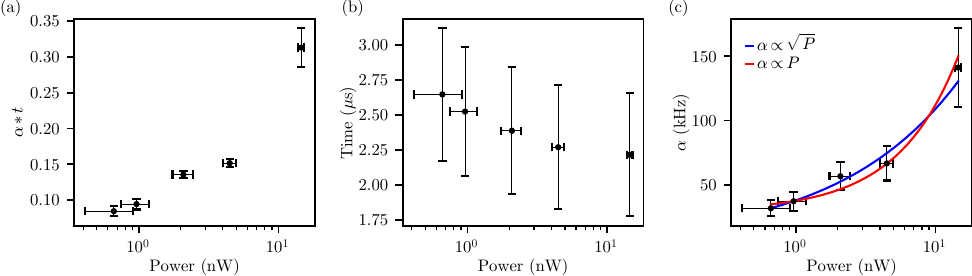}
    \caption{Time dynamics of spectral diffusion. (a) Product of the diffusion rate, $\alpha$, and diffusion time, $t$, as a function of laser power. These values are calculated from the ratio of the pump-probe fit values for the narrowed linewidths relative to the two-laser linewidths at low powers.  (b) Modeled time scale for probe excitation using a master equation solver. This time scale between initialization from pump laser excitation and emission following probe excitation serves as an approximation of the time the system is allowed to diffuse in the case of effective resonance checking. (c) Values for the diffusion rate, $\alpha$. Both a linear and square root power dependence fit for $\alpha$ are shown.}
    \label{fig:alpha}
\end{figure*}

\begin{figure*}
    \centering
    \includegraphics[]{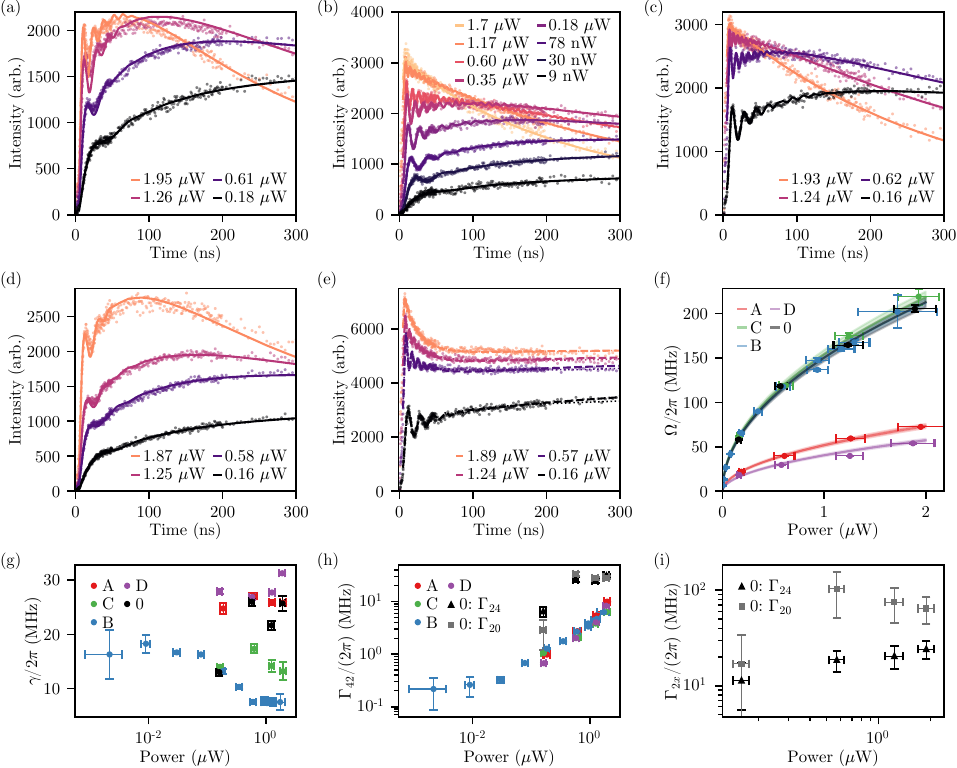}
    \caption{(a-e) Optical Rabi oscillation data taken at different powers for the (a) A transition, (b) B transition, (c) C transition, (d) D transition, and the (e) degenerate 0 field transition. Fits to the data using our model with different rates to and from the dark state are shown with solid lines ($\Gamma_{42}$ for (a-d)), dashed lines ($\Gamma_{42}$ and $\Gamma_{24}$ for (e)), and dotted lines ($\Gamma_{42}$ and $\Gamma_{20}$ for (e)). The fit (f) Rabi frequencies, (g) optical dephasing, and relaxation (h) to and (i) from the dark state for each relevant transition and power in figures (a-e). For the zero field transition, we distinguish the fit values in (h) and (i) between the model including $\Gamma_{24}$ and the model including $\Gamma_{20}$.}
    \label{fig:sm rabi}
\end{figure*}

From the values of $\Gamma_\mathrm{pp}$, we can directly calculate the product $\alpha t$ using \cref{eq:gamma(t)}, which we plot as a function of power in \cref{fig:alpha}(a). We then approximate the time scale $t$ the system is allowed to diffuse in the correlated regime by simulating the characteristic time for population inversion driven by the probe laser. To do this, we solve the time dependent master equation solution for our system as described in the main text with Rabi frequencies determined using the power dependencies found in \cref{fig:sm rabi}(f). With an exponential fit to the master equation solutions at each power, we get the characteristic timescales shown in \cref{fig:alpha}(b). Finally, we use our approximated values for $t$ to extract $\alpha$ from $\alpha t$, which we show in \cref{fig:alpha}(c). Both linear and square root power dependencies fit the $\alpha$ values similarly well, meaning we cannot distinguish whether $\alpha$ varies from a one or two photon process. Both of these fits are displayed in \cref{fig:PLE sm}(c). Tracing each of these models back, we get zero power linewidths of $76.1(3)$~MHz and $27.33(12)$~MHz for $\alpha\propto P$ and $\alpha\propto\sqrt{P}$ respectively.

\section{Complete dataset of optical Rabi oscillations}

In \cref{fig:sm rabi}(a-e) we show datasets of optical Rabi oscillations taken on each of the four spin-resolving optical transitions at $B=226$~mT, and at the degenerate zero-field T0-TX0 transition. For the data at 226~mT, state initialization is performed by optical pumping. At 0~mT, the initialization pulse is replaced by a wait time $t_\mathrm{wait} = 4~\mu$s. When fitting this data, we ignore the first 5~ns in which we get artifacts from imperfections in pulse shaping for short times. Additionally, the model at zero field is simplified to reflect the degeneracy between the excited states and ground states: $\ket{g} = \ket{0}$ and $\ket{e} = \ket{2}$ to keep the naming similar to the main model.

In \cref{fig:sm rabi}(f) we plot the same Rabi frequency power dependence as shown in the main text for comparison to the data and fits used to produce it. We also show the optical dephasing and relaxations rates to and from the dark state produced by fitting our model in \cref{fig:sm rabi}(g-i). At 226~mT we find a notable difference in $\gamma$ between the spin preserving transitions (B and C) and the spin flipping transitions (A and D).

When fitting the data at 226~mT, we saw no distinct difference in behavior between a model with decay from the dark state back to the excited state ($\sqrt{\Gamma_{24}}\ket{2}\bra{4}$), a model with decay from the dark state to the ground state ($\sqrt{\Gamma_{20}}\ket{2}\bra{0}$), or a model with no path out of the dark state. Because of this, we choose the simplest model with no decay out of the dark state to fit our data. At zero field, however, the steady state emission seen following the rapid decay at high power requires a path back from the dark state to balance the population. We still cannot distinguish between the $\Gamma_{24}$ and $\Gamma_{20}$ pathways in the observed behavior, so we present both models in \cref{fig:sm rabi}(e) and the values fit from each in \cref{fig:sm rabi}(h) and (i). In \cref{fig:sm rabi}(f) and (g), we take the weighted average of the values from each fit of the zero field data. In \cref{fig:sm rabi}(h), $\Gamma_{42}$ monotonically increases with optical power consistently between transitions A--D. At 0~mT, however, $\Gamma_{42}$ is significantly elevated and appears to plateau around $2\pi\times30$~MHz above 500~nW. For the model with decay back to the excited state, $\Gamma_{24}$ monotonically increases, while for the model with decay to the ground state $\Gamma_{20}$ appears to plateau at the same power as $\Gamma_{42}$.

\begin{figure}
    \centering
    \includegraphics[]{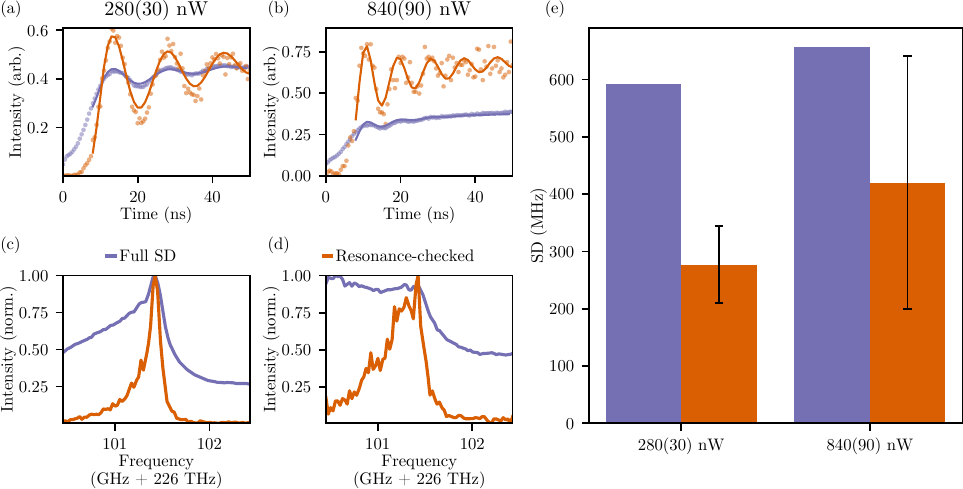}
    \caption{Optical Rabi oscillations of the B transition with and without post-selection on a successful resonance check for an optical power of (a) 280(30)~nW and (b) 840(90)~nW. Time dynamic model of Rabi oscillations fit to the data shown with the solid lines. Corresponding PLE to the Rabi oscillations of the B transition with and without post-selection on a successful resonance check for an optical power of (c) 280(30)~nW and (d) 840(90)~nW. The PLE is conducted using the same pulse sequence as for the Rabi oscillations, with the B pulse fixed at 10~ns. (e) Comparison of the full spectral diffusion linewidth and the spectral diffusion values fit using the Rabi oscillation model in (a) and (b).}
    \label{fig:sm rc rabi}
\end{figure}

Additionally, we show another power for RC Rabi oscillations in \cref{fig:sm rc rabi}. For each RC Rabi dataset we include the corresponding PLE spectra for both the checked and unchecked counts as well as a comparison of the full spectral diffusion magnitude to that fit from the resonance-checked data. We note that in the PLE spectra there exists a tail on the low frequency end of the lineshape, which arises due to the changing SD distribution and increasing counts from the overlap of the B and C transitions as they broaden with power. As with the previous data set, we ignore the first 8~ns in which we get artifacts from imperfections in pulse shaping, adjusted for small changes in the pulse timings.

\section{Optical transition Rabi asymmetry}

The measured optical Rabi conversion factors for the nominally spin-flipping transitions A and D exhibit an appreciable asymmetry, with the conversion factor for transition A exceeding that for D by approximately 28\%, corresponding to a ratio of \(1.28(6)\). A smaller asymmetry is observed between the spin-preserving transitions B and C, with a C/B ratio of \(1.030(35)\). For cavity-mediated optical excitation, the Rabi frequency per square root of incident optical power depends on both the projection of the transition dipole moment onto the cavity polarization and the frequency-dependent intra-cavity field amplitude,
\begin{equation}
    \frac{\Omega_i}{\sqrt{P_i}}
    \propto
    \frac{|\hat{\mathbf{e}}_{c}\cdot\mathbf{d}_i|}
    {\sqrt{1+4(\nu_i-\nu_c)^2/\kappa_c^2}},
    \label{eq:cavity_rabi_asymmetry}
\end{equation}
where \(\mathbf{d}_i\) is the transition dipole moment, \(\nu_i\) is the optical transition frequency, \(\nu_c\) is the resonance frequency of the cavity, and \(\kappa_c=\nu_c/Q\) is the cavity linewidth. Evaluating the cavity response at the measured transition frequencies gives an intra-cavity field amplitude that is 1.5\% larger at transition C than at B and 5.5\% larger at transition A than at D. In the absence of external strain, our transition dipole moment (TDM) calculations yield optical coupling amplitude ratios of C/B = 0.995 and A/D = 0.988 for the assumed cavity polarization. Multiplying these ratios by the corresponding cavity field amplitude ratios gives predicted Rabi conversion factor ratios of C/B = 1.010 and A/D = 1.042. Although the calculated C/B ratio agrees with experiment within the measurement uncertainty, the predicted 4.2\% enhancement of transition A relative to D is substantially smaller than the measured 28\% enhancement. The remaining asymmetry suggests additional modifications to the optical transition matrix elements.

\begin{figure}[htbp]
    \centering
    \includegraphics[width=\linewidth]{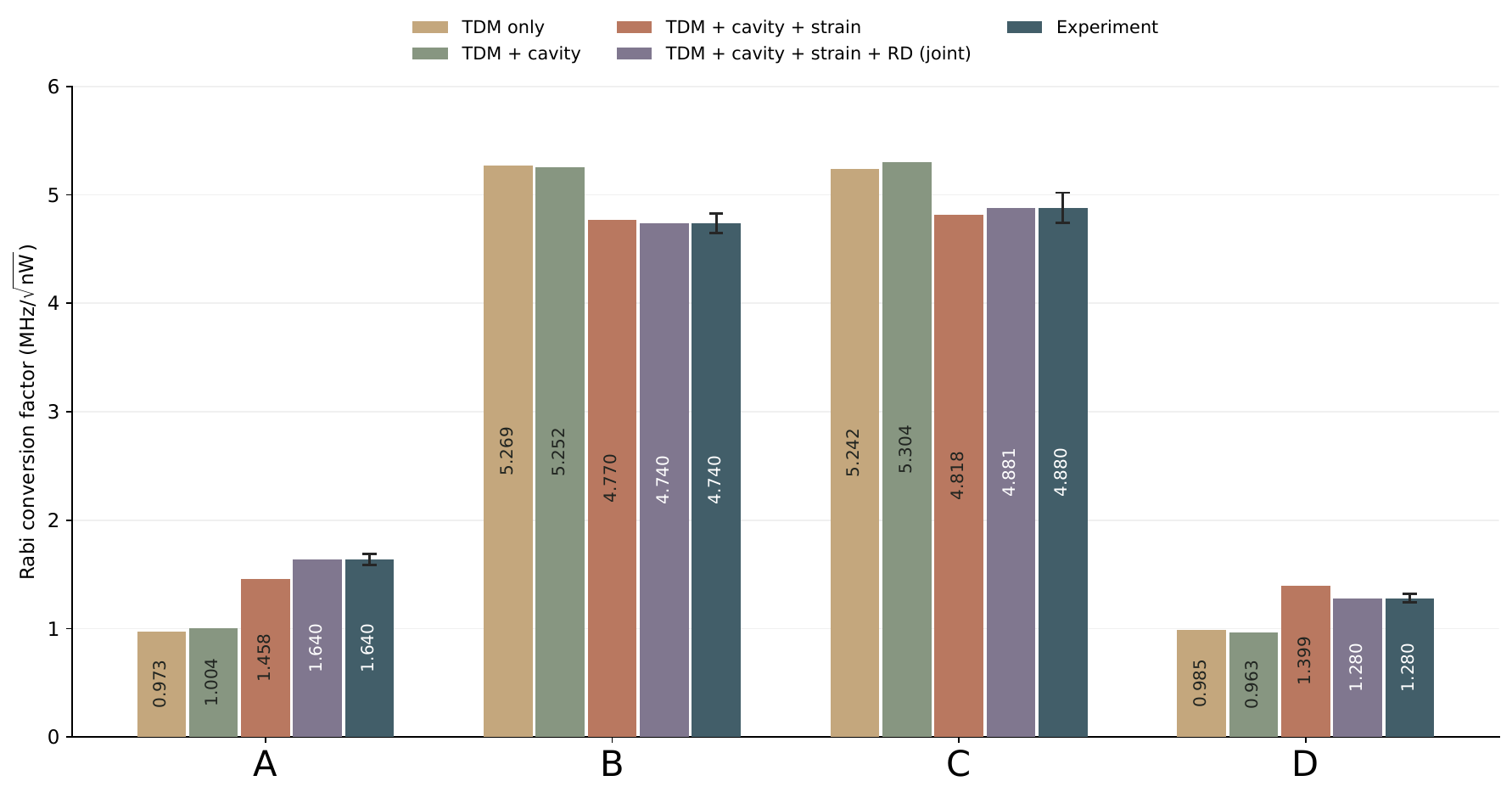}
    \caption{Measured and calculated optical Rabi conversion factors for transitions A--D. The calculated values illustrate the successive inclusion of the frequency-dependent cavity response, external strain, and effective Rashba- and Dresselhaus-like (RD) corrections to the optical transition operator. External strain increases the relative coupling amplitudes of the spin-flipping transitions A and D, while the additional RD correction reproduces the asymmetry between them. The RD results shown correspond to the joint optimization of strain and optical-operator corrections. For each model, a single common optical conversion scale is fitted to all four measured conversion factors. Error bars represent the reported experimental uncertainties.}
    \label{fig:tdm_comparison}
\end{figure}

To investigate the influence of the local environment on the transition dipole moments, we incorporate external strain into the bound-exciton Hamiltonian through a Pikus--Bir-type strain interaction, retaining the frequency-dependent cavity response throughout all subsequent calculations. Strain modifies the orbital and spin composition of the hole eigenstates, thereby redistributing the optical transition amplitudes. A joint fit to the measured Rabi conversion factors and relative optical transition frequencies yields a deviatoric strain tensor with a Frobenius norm of approximately \(50\times10^{-6}\). As shown in Fig.~\ref{fig:tdm_comparison}, the inclusion of strain substantially improves the agreement with the measured conversion factors by increasing the optical coupling amplitudes of both spin-flipping transitions relative to the spin-preserving transitions. However, the calculated A/D and C/B ratios remain essentially unchanged at 1.042 and 1.010, respectively. Thus, while strain improves the overall distribution of transition amplitudes, strain-induced eigenstate mixing alone does not account for the observed A/D asymmetry within the parameter regime considered here.

Additional spin-orbit-mediated mixing arising from local symmetry reduction may modify the optical transition amplitudes without producing comparably large changes in the electronic spectrum. To examine this possibility, we introduce a magnetic-field-dependent correction to the projected optical transition operator,
\begin{equation}
    \hat{d}_{\mathrm{eff}}
    =
    \hat{d}_0+\delta\hat{d}_{\mathrm{SO}},
    \label{eq:effective_optical_operator}
\end{equation}
where \(\delta\hat{d}_{\mathrm{SO}}\) contains two effective contributions motivated by Rashba- and Dresselhaus-like spin-orbit tensor symmetries. Such corrections can be particularly significant for weaker spin-flipping transitions, for which interference between the reference and perturbative transition amplitudes can produce substantial relative changes in optical coupling.

With the strain tensor fixed, fitting the two effective spin-orbit coefficients yields an optical-operator perturbation of approximately 5.3\% in relative Frobenius norm, \(\|\delta\hat{d}_{\mathrm{SO}}\|_F/\|\hat{d}_0\|_F\), reproducing all four measured Rabi conversion factors within their experimental uncertainties, with A/D and C/B ratios of 1.280 and 1.034, respectively. Joint optimization of the strain tensor and the effective spin-orbit coefficients further improves this agreement (Fig.~\ref{fig:tdm_comparison}), yielding A/D and C/B ratios of 1.281 and 1.030, with a relative optical-operator perturbation of 5.1\% and only a marginal increase in the strain magnitude from approximately \(50\times10^{-6}\) to \(52\times10^{-6}\). The agreement with the measured relative optical transition frequencies remains essentially unchanged. These results demonstrate that modest perturbations to the electronic states and optical transition operator can account for the observed asymmetry. Although the present measurements do not uniquely identify its microscopic origin, they highlight the sensitivity of the weaker optical transitions to local strain and symmetry-dependent spin-orbit mixing.

\section{CPT pulse sequence}

Since our excitation laser is pulsed to temporally filter excitation photons from emitted photons, its' frequency spectrum is subject to the fourier transform of the duty cycle of the pulse sequence. For pulse length $t_\text{p}$ and off time for detection $t_\text{d}$, the pulse sequence will cause sidebands at integer intervals $f_n=n/(t_\text{p}+t_\text{d})$ with amplitudes $A_n=\mathrm{sinc}(\pi nt_\text{p}/(t_\text{p}+t_\text{d}))$. The full-width half-maximum (FWHM) of this response is roughly $f_\text{FWHM}\approx1.2*t_\text{p}/(t_\text{p}+t_\text{d})^2$.

\begin{figure}
    \centering
    \includegraphics[]{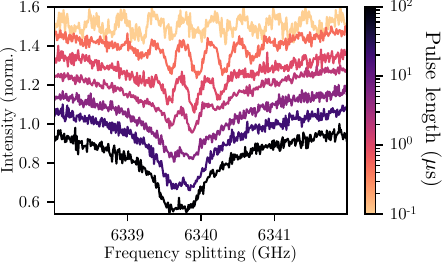}
    \caption{CPT resonance lineshape as a function of pulse length.}
    \label{fig:cpt fourier}
\end{figure}

For typical PLE pulse lengths used in this work (0.1-1~$\mu$s) the optical linewidth of the T centre is sufficient to obscure any effects from these additional frequency components in the laser. However, the CPT resonance linewidths measured in this work ($\lesssim1$~MHz) are narrow enough to be affected by the frequencies produced on these time scales. In \cref{fig:cpt fourier} we test the impact of the duty cycle on the observed CPT resonance by fixing $t_\text{d}=2~\mu$s and varying $t_\text{p}$ from 0.1-100~$\mu$s. At 100~$\mu$s the amplitude response is limited to $f_\text{FWHM}\approx10$~kHz, which is much narrower than the observed linewidth, but the increased duty cycle dramatically increases the measurement time needed to achieve the same signal to noise ratio. As a compromise, we use a pulse length of 10~$\mu$s which corresponds to $f_\text{FWHM}\approx100$~kHz.

Additionally, it is important to note that a pulse length of 10~$\mu$s is significantly greater than the excited state lifetime of the emitter, allowing the system to approach steady-state behavior, which can be seen in the increasing depth of the CPT resonance with pulse length in \cref{fig:cpt fourier}.

\end{document}